\documentclass{elsarticle}
\usepackage{graphicx}%
\usepackage{multirow}%
\usepackage{amsmath,amssymb,amsfonts}%
\usepackage{amsthm}%
\usepackage{mathrsfs}%
\usepackage[title]{appendix}%
\usepackage{xcolor}%
\usepackage{textcomp}%
\usepackage{manyfoot}%
\usepackage{booktabs}%
\usepackage{algorithm}%
\usepackage{algorithmicx}%
\usepackage{algpseudocode}%
\usepackage{listings}%
\usepackage{verbatim}
\usepackage{enumitem}
 \usepackage{comment}
 \usepackage{amsmath}
 
 \journal{}
\begin{document}

\begin{frontmatter}

\title{The adaptive map revisited: basin statistics and evolutionary predictability}

\author[mymainaddress]{Jos\'e F.  Fontanari}

\address[mymainaddress]{Instituto de F\'{\i}sica de S\~ao Carlos, Universidade de S\~ao Paulo, 13566-590 S\~ao Carlos, S\~ao Paulo, Brazil}

\begin{abstract}
We revisit the adaptive map, a random dynamical system in which evolutionary trajectories are constrained by the fitness ordering of the configurations. We establish an exact correspondence between the partition of the configuration space into basins of attraction and the partition of a uniformly random permutation into cycles. This correspondence yields exact finite-size basin statistics and shows that the ranked basin weights converge to a Poisson--Dirichlet distribution. Despite the vanishing density of attractors in the thermodynamic limit, the basin weights exhibit macroscopic sample-to-sample fluctuations. We determine the amplitudes of the singularities in the probability density of the second-order basin-weight power sum and clarify the statistical similarities and differences between the multivalley structures of random maps and mean-field spin glasses. We then investigate evolutionary predictability by comparing searches starting from the same configuration on independent realizations of the adaptive map. Whereas the probability of reaching the same attractor approaches a nonzero constant, the probability of following exactly the same trajectory vanishes algebraically, and the normalized overlap between trajectories vanishes in probability. The exact power sums of the trajectory probabilities reveal qualitatively different asymptotic behaviors of the R\'enyi entropies depending on their order $q$. Interpreting $q$ as both a replica number and an effective inverse temperature, we identify a transition between ensembles of finite and algebraically diverging trajectory lengths. Remarkably, the actual evolutionary dynamics corresponds to the marginal case $q=1$, at which the mean trajectory length diverges logarithmically. Our results provide an exact statistical-mechanical characterization of the coexistence of reproducible evolutionary outcomes and unpredictable evolutionary histories.
\end{abstract}

\end{frontmatter}

\section{Introduction}
\label{sec:introduction}

Evolutionary adaptation can be viewed as a search process on a fitness landscape, in which mutations generate new configurations and natural selection favors transitions towards configurations of higher fitness. The statistical properties of such searches depend crucially on the ruggedness of the fitness landscape and on the set of mutationally accessible configurations. The pioneering work of Kauffman and Levin~\cite{kauffman1987} established a theoretical framework for the study of adaptive walks on rugged fitness landscapes, which was subsequently developed through the $NK$ model~\cite{kauffman1989,kauffman1993} and extended to coevolving species through the $NKC$ model~\cite{kauffman1991}.

A complementary approach to the study of complex dynamical systems originated with Kauffman's random Boolean networks~\cite{kauffman1969}, which were introduced as models of genetic regulatory systems. Despite the randomness of the interactions and of the Boolean functions governing the dynamics, the time evolution is deterministic once these quantities have been specified. Derrida and Flyvbjerg~\cite{derrida1986multivalley} investigated the statistical properties of the basins of attraction of these networks, finding numerical evidence for the existence of macroscopic basins whose weights fluctuate from sample to sample in the thermodynamic limit. They also found remarkable similarities between the statistics of the basin weights and those of the valleys in the mean-field theory of spin glasses~\cite{mezard1986}.

In the limit of maximal connectivity, in which each Boolean variable depends on all the variables of the network, and for independently generated unbiased Boolean truth tables, Kauffman's model reduces to the classical random map model. In this model, each configuration is assigned a successor chosen independently and uniformly at random from the entire configuration space. Derrida and Flyvbjerg~\cite{derrida1987map} obtained exact results for the statistical properties of the basins of attraction of this model, showing that, despite the similarities with mean-field spin glasses, the corresponding weight distributions are quantitatively different. These investigations also led to the study of random interval-breaking processes as a mathematical framework for characterizing the statistical properties of random partitions~\cite{derrida1987}.

Motivated by these developments, the adaptive map was introduced in~\cite{fontanari1991} as a simple model of evolutionary searches in which the geometry of the configuration space is replaced by a random mapping constrained by the fitness ordering of the configurations. Unlike the classical random map, the adaptive map does not allow periodic attractors other than fixed points, since fitness increases strictly along nonstationary trajectories. Moreover, unlike stochastic adaptive-walk models, the adaptive map assigns a unique evolutionary successor to each configuration, thereby defining a partition of the configuration space into disjoint basins of attraction. This construction shifts the emphasis from the statistical properties of individual adaptive walks to the statistical structure of the basins themselves. Analytical investigations of individual adaptive walks on maximally rugged fitness landscapes were subsequently carried out by Flyvbjerg and Lautrup~\cite{flyvbjerg1992}, who derived expressions for the distributions of their lengths and durations. Their results provided the basis for an analytical study of the transition between frozen and active evolutionary regimes in a model of coevolving species~\cite{bak1992}.

An important question in evolutionary biology concerns the reproducibility of adaptive searches, often framed in terms of replaying the evolutionary tape~\cite{gould1989,morris2010}. In this context, it is important to distinguish evolutionary accessibility from evolutionary predictability. Whereas studies of evolutionary accessibility focus on the existence and number of selectively accessible pathways connecting prescribed initial and final configurations~\cite{weinreich2006,franke2011,schmiegelt2014}, studies of evolutionary predictability take into account the probabilities with which these pathways are realized~\cite{roy2009,lobkovsky2011,lobkovsky2012,devisser2014,campos2019}. In particular, Roy~\cite{roy2009} introduced the probability that two independent searches follow exactly the same trajectory as a measure of evolutionary repeatability, emphasizing that the number of accessible pathways alone does not determine the predictability of evolution.

In the present work, we revisit the adaptive map and establish an exact connection between its basin statistics and the uniform interval-breaking process studied by Derrida and Flyvbjerg~\cite{derrida1987}. This connection yields exact finite-size results and corrects the original analysis of the fluctuations of the basin weights~\cite{fontanari1991}. In particular, the probability that searches from independently chosen random initial configurations evolve towards the same attractor remains a fluctuating quantity in the thermodynamic limit. We also determine the amplitudes associated with the singularities of its probability density and clarify the relationship between the multivalley structures of random maps and mean-field spin glasses.

The deterministic nature of the adaptive map allows us to distinguish the variability arising from the choice of initial configuration from that arising from changes in the map itself. We investigate the latter by comparing searches starting from the same configuration on independent realizations of the adaptive map. Since the final configuration is not prescribed, we can distinguish the probability of reaching the same attractor from that of following exactly the same trajectory. We show that the effective number of evolutionary trajectories exhibits qualitatively different asymptotic behaviors depending on the order of the R\'enyi entropy used to characterize the trajectory probability distribution. A statistical-mechanical representation of this distribution reveals that the actual evolutionary dynamics corresponds to the marginal case separating ensembles of finite and algebraically diverging trajectory lengths. We also characterize the similarity of trajectories through the configurations they share. A central result is that evolutionary outcomes can remain reproducible even when both the probability of reproducing the entire evolutionary trajectory and the normalized overlap between trajectories vanish in the thermodynamic limit.


\section{The adaptive map}
\label{sec:original}

The adaptive map introduced in~\cite{fontanari1991} describes evolutionary searches on a fitness landscape consisting of $M$ configurations with distinct fitness values. Without loss of generality, the configurations are labeled in decreasing order of fitness, so that configuration $1$ corresponds to the global fitness maximum and configuration $M$ to the least fit configuration. This convention reverses the ordering adopted in~\cite{fontanari1991} and simplifies the analysis considerably.

For each configuration $j=1,\ldots,M$, we choose independently and uniformly at random an integer $B(j)$ from the set $\{1,\ldots,j\}$, i.e.,
\begin{equation}
\Pr[B(j)=k]=\frac{1}{j}, \qquad k=1,\ldots,j.
\label{eq:original_map}
\end{equation}
The random map $B$ is generated once and kept fixed throughout each evolutionary search. Starting from an arbitrary configuration $j_0$, the adaptive walk is defined by the iteration
\begin{equation}
j_{t+1}=B(j_t).
\end{equation}
Since $B(j)\leq j$, every trajectory terminates at a fixed point of the map. These fixed points, referred to hereafter as attractors, partition the configuration space into disjoint basins of attraction.

Let $X_j$ be the indicator variable that takes the value one if configuration $j$ is an attractor and zero otherwise. Equation~(\ref{eq:original_map}) implies that the $X_j$ are independent Bernoulli random variables with
\begin{equation}
\Pr(X_j=1)=\frac{1}{j}.
\label{eq:root_probability}
\end{equation}
In particular, configuration $1$ is always an attractor.

Let $A_M=\sum_{j=1}^M X_j$ denote the total number of attractors and $L_j$ the number of strictly fitness-increasing steps in an adaptive walk starting from configuration $j$. As shown in Appendix~\ref{app:attractors_walks}, $L_j$ and $A_j-1$ have the same distribution. In particular, for large $M$ and $j$,
\begin{equation}
\langle A_M\rangle\sim\ln M, \qquad \langle L_j\rangle\sim\ln j.
\end{equation}
The variances of these quantities also grow logarithmically, so that their relative fluctuations vanish in the limit of large $M$ and $j$, respectively. The exact finite-size distributions derived in Appendix~\ref{app:attractors_walks} replace the approximate Poisson distributions obtained in~\cite{fontanari1991}.


\section{Exact basin statistics}
\label{sec:basin_statistics}

\subsection{Fitness-resolved basin statistics}
\label{sec:basin_weights}

Let $S_r(j)$ denote the size of the basin associated with attractor $r$, considering only configurations $1,\ldots,j$, where $j\geq r$. Throughout this subsection, averages involving $S_r(j)$ are conditional on configuration $r$ being an attractor, so that $S_r(r)=1$.

The ordering of the configurations according to their fitness allows us to construct the basins sequentially. Adding configuration $j+1$ cannot alter the basin membership of the previous $j$ configurations. Furthermore, configuration $j+1$ joins the basin of attractor $r$ if and only if $B(j+1)$ belongs to that basin. Consequently,
\begin{equation}
S_r(j+1)=
\begin{cases}
S_r(j)+1, & \text{with probability } \dfrac{S_r(j)}{j+1},\\[2mm]
S_r(j), & \text{with probability } 1-\dfrac{S_r(j)}{j+1}.
\end{cases}
\label{eq:basin_growth}
\end{equation}
This growth process is equivalent to a two-color P\'olya urn initialized with one ball of the first color and $r$ balls of the second color~\cite{feller1968}. Accordingly, the exact conditional distribution of the basin size is the beta-binomial distribution
\begin{equation}
\Pr[S_r(M)=s\mid X_r=1]=\binom{M-r}{s-1}\frac{\mathrm{B}(s,M-s+1)}{\mathrm{B}(1,r)},
\label{eq:beta_binomial}
\end{equation}
where $s=1,\ldots,M-r+1$ and $\mathrm{B}(x,y)$ denotes the beta function.

The moments of the basin size can be obtained directly from equation~(\ref{eq:basin_growth}). Introducing the rising factorial $s^{\overline{q}}=s(s+1)\cdots(s+q-1)$, where $q$ is a positive integer, we obtain the recursion $\langle S_r(j+1)^{\overline{q}}\rangle=[1+q/(j+1)]\langle S_r(j)^{\overline{q}}\rangle$. Since $S_r(r)=1$, iteration gives
\begin{equation}
\left\langle S_r(M)^{\overline{q}}\right\rangle=q!\frac{\Gamma(M+q+1)\Gamma(r+1)}{\Gamma(M+1)\Gamma(r+q+1)}.
\label{eq:basin_factorial_moments}
\end{equation}
Defining the basin weight $W_r=S_r(M)/M$, we obtain the exact finite-size results
\begin{equation}
\langle W_r\rangle_M=\frac{M+1}{M(r+1)}
\label{eq:conditional_mean}
\end{equation}
and
\begin{equation}
\operatorname{Var}_M(W_r)=\frac{r(M-r)(M+1)}{M^2(r+1)^2(r+2)}.
\label{eq:conditional_variance}
\end{equation}
For fixed $r$, taking the thermodynamic limit $M\to\infty$ in equation~(\ref{eq:basin_factorial_moments}) yields
\begin{equation}
\left\langle W_r^q\right\rangle=\frac{\Gamma(q+1)\Gamma(r+1)}{\Gamma(r+q+1)}.
\label{eq:limiting_basin_moments}
\end{equation}
These are the moments of a beta distribution with parameters $1$ and $r$~\cite{johnson1995}. Hence, the limiting probability density of the basin weight, conditional on configuration $r$ being an attractor, is
\begin{equation}
f_r(w)=r(1-w)^{r-1}, \qquad 0<w<1.
\label{eq:conditional_basin_density}
\end{equation}
In particular, the basin weight of the global fitness maximum ($r=1$) is uniformly distributed over the unit interval. In fact, equation~(\ref{eq:beta_binomial}) shows that the size of this basin is uniformly distributed over the integers $1,\ldots,M$ for any finite $M$.

Equations~(\ref{eq:conditional_mean}) and (\ref{eq:conditional_variance}) yield the relative variance in the thermodynamic limit,
\begin{equation}
\frac{\operatorname{Var}(W_r)}{\langle W_r\rangle^2}=\frac{r}{r+2}.
\label{eq:relative_basin_variance}
\end{equation}
Thus, the basin weights exhibit substantial sample-to-sample fluctuations, even when conditioned on the fitness ranks of their attractors.

This result corrects equation~(15) of~\cite{fontanari1991}, where the conditional distribution of the basin weights was found to be a delta function centered at their mean. The error in that calculation arose from neglecting the possibility that adaptive walks starting from different configurations merge before reaching their common attractor. Although the resulting expression for the conditional mean of the basin weights was correct, the higher moments were not. The sequential construction in equation~(\ref{eq:basin_growth}) accounts for the coalescence of adaptive trajectories automatically.

From an evolutionary perspective, the uniform distribution of the basin weight of the global fitness maximum is particularly remarkable. For instance, in the thermodynamic limit, the probability that fewer than $10\%$ of the initial configurations lead to the global fitness maximum is equal to the probability that more than $90\%$ of them do so. Thus, even in a configuration space of arbitrarily large size, the fraction of initial configurations from which the global fitness maximum can be reached varies widely among different realizations of the adaptive map.

\subsection{Random partitions and interval breaking}
\label{sec:partition}

The sequential construction of the basins reveals a direct connection between the adaptive map and a well-known random partition process. Suppose that the first $j$ configurations are partitioned into $a$ basins of sizes $s_1,\ldots,s_a$, with $\sum_{i=1}^a s_i=j$. Upon adding configuration $j+1$, a new basin is created with probability $1/(j+1)$, whereas an existing basin of size $s_i$ grows by one with probability $s_i/(j+1)$. These transition probabilities coincide with those of the Chinese restaurant process with parameter $\theta=1$~\cite{pitman2006}. Equivalently, the partition of the configuration space into basins has the same distribution as the partition of $M$ labeled elements into the cycles of a uniformly random permutation.

In particular, let $C_s$ denote the number of basins of size $s$, so that $\sum_{s=1}^M sC_s=M$. The probability of a given vector $(C_1,\ldots,C_M)$ is
\begin{equation}
\Pr(C_1=c_1,\ldots,C_M=c_M)=\prod_{s=1}^M\frac{1}{s^{c_s}c_s!},
\label{eq:ewens}
\end{equation}
provided that $\sum_{s=1}^M sc_s=M$, and is zero otherwise. Equation~(\ref{eq:ewens}) is the Ewens sampling formula with parameter $\theta=1$~\cite{ewens1972}. It implies
\begin{equation}
\langle C_s\rangle=\frac{1}{s}, \qquad s=1,\ldots,M.
\label{eq:basin_size_count}
\end{equation}

An immediate consequence of the correspondence with random permutations is a recursive construction of the partition. As shown in Section~\ref{sec:basin_weights}, the size of the basin of configuration $1$ is uniformly distributed over $\{1,\ldots,M\}$. Conditional on this size being $s$, the partition of the remaining $M-s$ configurations, after relabeling them in increasing order of their original ranks, has the same law as the basin partition of an adaptive map with $M-s$ configurations.

Let $1=r_1<r_2<\cdots<r_{A_M}$ denote the fitness ranks of the attractors in a given realization of the map. We define $V_i=W_{r_i}$ as the basin weight of the $i$th fittest attractor. Note that, for a fixed index $i$, the fitness rank $r_i$ is itself a random variable. The recursive construction of the partition then implies that, in the thermodynamic limit, the basin weights $V_i$ have the representation
\begin{equation}
V_i=U_i\prod_{k=1}^{i-1}(1-U_k),
\label{eq:stick_breaking}
\end{equation}
where the $U_i$ are independent random variables uniformly distributed over $(0,1)$.

Equation~(\ref{eq:stick_breaking}) is precisely the uniform interval-breaking process studied by Derrida and Flyvbjerg~\cite{derrida1987}. Although the mean basin weights decrease exponentially with the attractor index, $\langle V_i\rangle=2^{-i}$, the weights themselves need not decrease monotonically in a given realization of the map. The sequence obtained by rearranging the basin weights in decreasing order of magnitude, rather than in decreasing order of attractor fitness, has the Poisson--Dirichlet distribution PD$(0,1)$~\cite{pitman2006}.

\subsection{Statistics of basin-weight power sums}
\label{sec:participation}

A convenient characterization of the statistical properties of the basins is provided by the power sums of the basin weights,
\begin{equation}
Y_q=\sum_i V_i^q, \qquad q>1.
\label{eq:generalized_participation}
\end{equation}
In particular, $Y=Y_2$ is the probability that two configurations chosen independently and uniformly at random evolve toward the same attractor on a given realization of the map. More generally, for integer $q>1$, $Y_q$ is the probability that $q$ such searches have identical evolutionary outcomes.

Using equation~(\ref{eq:basin_size_count}), we obtain the exact finite-size expression
\begin{equation}
\langle Y_q\rangle_M=\frac{1}{M^q}\sum_{s=1}^M s^{q-1}.
\label{eq:finite_participation}
\end{equation}
Consequently,
\begin{equation}
\langle Y_q\rangle=\frac{1}{q}
\label{eq:mean_participation}
\end{equation}
in the thermodynamic limit.

To determine the fluctuations of $Y$, we use the interval-breaking representation (\ref{eq:stick_breaking}), which implies the distributional identity
\begin{equation}
Y\overset{\mathrm{d}}{=}U^2+(1-U)^2Y',
\label{eq:distributional_identity}
\end{equation}
where $U$ is uniformly distributed over $(0,1)$ and $Y'$ is an independent copy of $Y$. This identity was derived for the interval-breaking process in~\cite{derrida1987}.

Taking the second moment of equation~(\ref{eq:distributional_identity}) and using $\langle Y\rangle=1/2$, we obtain $\langle Y^2\rangle=7/24$, and hence
\begin{equation}
\operatorname{Var}(Y)=\frac{1}{24}, \qquad \frac{\operatorname{Var}(Y)}{\langle Y\rangle^2}=\frac{1}{6}.
\label{eq:participation_variance}
\end{equation}
The quantity $Y$ is therefore not self-averaging, in contrast to the number of attractors. In evolutionary terms, the degree of reproducibility of the outcomes of searches from random initial configurations remains strongly dependent on the realization of the map, even in the thermodynamic limit.

The probability density $\Pi(Y)$ satisfies the integral equation
\begin{equation}
\Pi(Y)=\int_0^1\mathrm{d}u\int_0^1\mathrm{d}t\,\Pi(t)\delta\left[Y-u^2-(1-u)^2t\right],
\label{eq:DF_delta}
\end{equation}
which is the uniform-breaking version of the equation derived in~\cite{derrida1987}. Rather than integrating over $t$, as in~\cite{derrida1987}, we integrate over $u$ to obtain
\begin{equation}
\Pi(Y)=\frac{1}{2}\int_0^Y\frac{\Pi(t)\,\mathrm{d}t}{\sqrt{Y-(1-Y)t}}+\int_Y^{b(Y)}\frac{\Pi(t)\,\mathrm{d}t}{\sqrt{Y-(1-Y)t}},
\label{eq:pi_integral}
\end{equation}
where
\begin{equation}
b(Y)=\min\left(1,\frac{Y}{1-Y}\right).
\label{eq:upper_limit}
\end{equation}
This representation is particularly convenient for analyzing the singularities of $\Pi(Y)$ and for determining the density numerically without resorting to a reconstruction from its moments.

As shown in Appendix~\ref{app:singularities}, the expansion of the probability density near the upper boundary of its support is
\begin{equation}
\Pi(1-\epsilon)=\frac{1}{2}+\frac{5}{8}\epsilon+O(\epsilon^2).
\label{eq:endpoint_expansion}
\end{equation}
Whereas the density is regular as $Y\to1^-$, it exhibits a hierarchy of singularities at the interior points $y_n=1/n$, with $n=2,3,\ldots$, as shown in~\cite{derrida1987}. In particular, near $y_2=1/2$, we obtain the one-sided singularity
\begin{equation}
\Pi\left(\frac{1}{2}+\epsilon\right)=\Pi\left(\frac{1}{2}\right)-2\sqrt{2\epsilon}+O(\epsilon), \qquad \epsilon\to0^+,
\label{eq:first_singularity}
\end{equation}
whereas the density has a finite left derivative at $Y=1/2$.

The remaining singularities arise through the propagation of this square-root singularity by the integral operator. As shown in Appendix~\ref{app:singularities}, the leading nonanalytic contribution near $y_n=1/n$ is
\begin{equation}
\Pi_{\mathrm{sing}}(Y)=A_n\left(Y-\frac{1}{n}\right)_+^{(n-1)/2}, \qquad n\geq2,
\label{eq:singularity_hierarchy}
\end{equation}
where $(x)_+=\max(x,0)$ and
\begin{equation}
A_n=-\frac{\pi^{(n-1)/2}n^{n-1/2}}{2(n-1)!\,\Gamma((n+1)/2)}.
\label{eq:singular_amplitudes}
\end{equation}
The exponents agree with those obtained in~\cite{derrida1987} for uniform interval breaking, whereas equation~(\ref{eq:singular_amplitudes}) provides the corresponding amplitudes. In particular, the singularity at $Y=1/3$ corresponds to a discontinuity in the first derivative of $\Pi(Y)$,
\begin{equation}
\Pi'(1/3^+)-\Pi'(1/3^-)=-\frac{9\sqrt{3}\pi}{4}.
\label{eq:derivative_discontinuity}
\end{equation}

\begin{figure}[t]
\centering
\includegraphics[width=\textwidth]{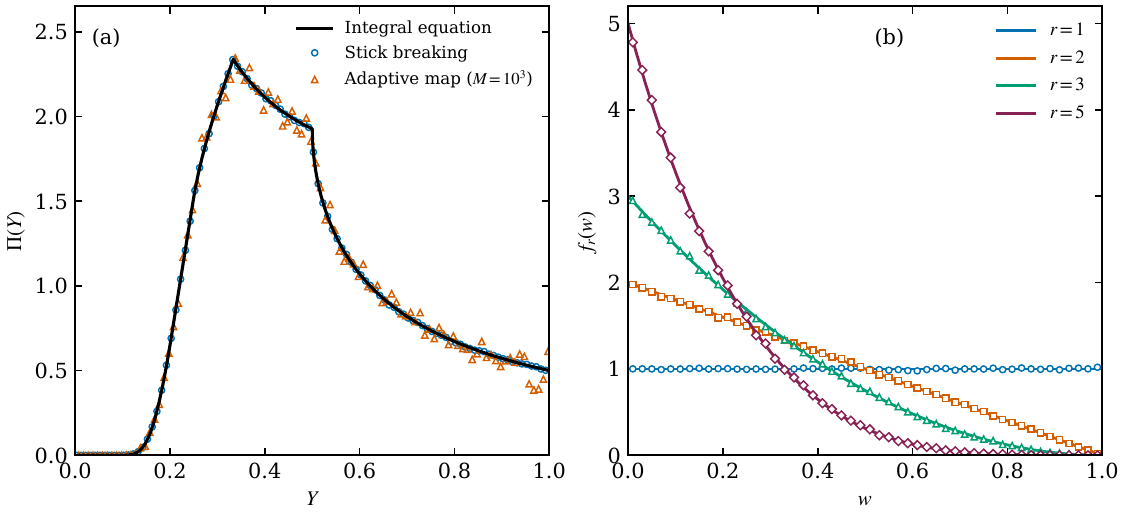}
\caption{Basin statistics of the adaptive map. (a) Probability density $\Pi(Y)$ of the quantity $Y=\sum_i V_i^2$. The solid curve is the numerical solution of equation~(\ref{eq:pi_integral}), whereas the circles and triangles represent Monte Carlo simulations of the uniform interval-breaking process and of the adaptive map with $M=10^3$ configurations, respectively. (b) Probability densities of the basin weights $w$, conditional on the configuration of fitness rank $r$ being an attractor, with $r=1$ corresponding to the global fitness maximum. The solid curves are the exact thermodynamic-limit predictions (\ref{eq:conditional_basin_density}), and the symbols are obtained from $10^6$ independent realizations of the adaptive map with $M=10^4$ configurations.}
\label{fig:original_adaptive_map}
\end{figure}

Figure~\ref{fig:original_adaptive_map}(a) shows the numerical solution of equation~(\ref{eq:pi_integral}) obtained by iterating the integral operator starting from a normalized trial density. The integration interval was discretized into $4000$ subintervals, and the square-root kernel was integrated analytically against a piecewise linear interpolation of the density. The resulting density reproduces the exact first two moments with absolute errors smaller than $10^{-6}$. The excellent agreement with Monte Carlo simulations of both the uniform interval-breaking process and the adaptive map confirms the connection between the two models.

The singularities at $Y=1/2$ and $Y=1/3$ are clearly visible in figure~\ref{fig:original_adaptive_map}(a). Those at $Y=1/n$ with $n\geq4$ are considerably less apparent in the density itself, since they manifest themselves in derivatives of progressively higher order, in agreement with equation~(\ref{eq:singularity_hierarchy}). Figure~\ref{fig:original_adaptive_map}(b) complements the distribution of $Y$ by displaying the fitness-resolved basin statistics. The agreement between the numerical results and equation~(\ref{eq:conditional_basin_density}) illustrates the importance of the fluctuations in the basin weights that were neglected in the original analysis~\cite{fontanari1991}.

It is instructive to compare the basin statistics of the adaptive map with those of the classical random map studied by Derrida and Flyvbjerg~\cite{derrida1987map}. Despite the fundamentally different nature of their attractors, the two models exhibit remarkably similar statistical structures. In modern probabilistic terminology, the limiting distributions of the ranked basin weights belong to the family of two-parameter Poisson--Dirichlet distributions PD$(\alpha,\theta)$, for which~\cite{pitman2006}
\begin{equation}
\langle Y_q\rangle=\frac{\Gamma(1+\theta)\Gamma(q-\alpha)}{\Gamma(1-\alpha)\Gamma(q+\theta)}, \qquad q>1.
\label{eq:general_pd_moments}
\end{equation}
Both models correspond to $\alpha=0$, with $\theta=1/2$ for the classical random map and $\theta=1$ for the adaptive map. In both cases, the mean number of attractors grows as $\theta\ln M$ for large $M$. In particular, for the classical random map one has~\cite{derrida1987map}
\begin{equation}
\langle Y\rangle=\frac{2}{3}, \qquad \operatorname{Var}(Y)=\frac{16}{315},
\end{equation}
to be compared with $\langle Y\rangle=1/2$ and $\operatorname{Var}(Y)=1/24$ for the adaptive map. Thus, imposing the fitness-ordering constraint eliminates periodic attractors other than fixed points and changes the parameter of the limiting Poisson--Dirichlet distribution, but preserves the fundamental random-partition structure, including the existence of macroscopic basins and the lack of self-averaging of their weights.

The connection with Poisson--Dirichlet distributions also allows us to revisit the analogy between the multivalley structure of random dynamical systems and that of mean-field spin glasses discussed by Derrida and Flyvbjerg~\cite{derrida1986multivalley}. Exact relations between the moments of the power sums of the valley weights were derived by Derrida and Toulouse~\cite{derrida1985toulouse} for the random energy model, confirming predictions of the replica symmetry breaking theory. In particular, Derrida and Flyvbjerg investigated numerically the validity of the following spin-glass relations for Kauffman's random Boolean networks:
\begin{equation}
\begin{split}
\langle Y^2\rangle&=\frac{1}{3}\left[\langle Y\rangle+2\langle Y\rangle^2\right],\\
\langle Y_3\rangle&=\frac{1}{2}\langle Y\rangle(1+\langle Y\rangle),\\
\langle Y_4\rangle&=\frac{1}{6}\langle Y\rangle(1+\langle Y\rangle)(2+\langle Y\rangle).
\end{split}
\label{eq:spin_glass_relations}
\end{equation}

Our exact results show that these relations do not hold for the adaptive map. Indeed, substituting $\langle Y\rangle=1/2$ into equation~(\ref{eq:spin_glass_relations}) yields $\langle Y^2\rangle=1/3$, $\langle Y_3\rangle=3/8$ and $\langle Y_4\rangle=5/16$, whereas the corresponding exact values for the adaptive map are $7/24$, $1/3$ and $1/4$, respectively. In particular, the variance of $Y$ for the adaptive map is exactly half that predicted by the spin-glass relation.

These differences can be understood in terms of the parameters of the Poisson--Dirichlet distribution. Whereas the classical random map and the adaptive map belong to the family PD$(0,\theta)$, the statistics of the pure-state weights in mean-field spin glasses with one-step replica symmetry breaking are described by the family PD$(\alpha,0)$~\cite{derrida1997,talagrand2003}. Setting $\theta=0$ in equation~(\ref{eq:general_pd_moments}) yields $\langle Y\rangle=1-\alpha$ and reproduces the expressions for $\langle Y_3\rangle$ and $\langle Y_4\rangle$ in equation~(\ref{eq:spin_glass_relations}). The expression for $\langle Y^2\rangle$ follows likewise from the joint moments of the weights. Hence, although both families exhibit macroscopic weights and non-self-averaging weight statistics, their power sums obey different statistical relations. The mean value of $Y$ alone is therefore insufficient to characterize the statistical structure of random partitions across these two families.

The differences between these random-partition models are also apparent in the singularities of the probability density $\Pi(Y)$. Although the singularities occur at the same locations $Y=1/n$, their exponents depend on the statistical properties of the weights~\cite{derrida1987}. For the classical random map, the singularity exponent is $(n-2)/2$, whereas for the spin-glass weight distribution PD$(\alpha,0)$ it is $n(\alpha+1/2)-3/2$. In contrast, for the adaptive map the exponent is $(n-1)/2$. In particular, whereas the probability density of the classical random map diverges logarithmically at $Y=1/2$, that of the adaptive map remains finite. Thus, the differences between these models extend beyond the moments of the basin-weight power sums to the analytical structure of their probability distributions.


\section{Predictability of evolutionary searches on independent maps}
\label{sec:predictability}

The analysis of the previous section concerns the reproducibility of evolutionary outcomes when the initial configurations are chosen independently on a given realization of the adaptive map. Here we address a complementary question: to what extent are evolutionary searches reproducible when they start from the same configuration but proceed on independent realizations of the map?

Since the dynamics is deterministic for a given realization of the map, all the variability considered in this section arises from the randomness of the map itself. We distinguish between the reproducibility of evolutionary outcomes, the predictability of evolutionary trajectories and the similarity between distinct trajectories.

\subsection{Reproducibility of evolutionary outcomes}
\label{sec:outcome_reproducibility}

Let $Q_j(r)$ denote the probability that a search starting from configuration $j$ terminates at configuration $r$, with $1\leq r\leq j$. Since the successor of configuration $j$ is chosen uniformly from $\{1,\ldots,j\}$, we have $Q_j(j)=1/j$ and, for $r<j$,
\begin{equation}
Q_j(r)=\frac{1}{j}\sum_{k=r}^{j-1}Q_k(r).
\label{eq:terminal_recursion}
\end{equation}
Comparing the recursion relations for $Q_{j+1}(r)$ and $Q_j(r)$ yields $Q_{j+1}(r)=Q_j(r)$ for $j>r$. Hence, using $Q_{r+1}(r)=1/[r(r+1)]$, we obtain
\begin{equation}
Q_j(r)=
\begin{cases}
\displaystyle\frac{1}{r(r+1)}, & 1\leq r<j,\\[6pt]
\displaystyle\frac{1}{j}, & r=j.
\end{cases}
\label{eq:terminal_distribution}
\end{equation}
In particular, a search starting from any configuration other than the global fitness maximum reaches that maximum with probability $1/2$, independently of the fitness rank of the initial configuration.

Consider now two searches starting from the same configuration $j$ on independent realizations of the adaptive map. The probability that they reach the same attractor is
\begin{equation}
R(j)=\sum_{r=1}^{j}Q_j(r)^2.
\label{eq:outcome_reproducibility}
\end{equation}
Using equation~(\ref{eq:terminal_distribution}), we find
\begin{equation}
R(j)=\frac{1}{j^2}+\sum_{r=1}^{j-1}\frac{1}{r^2(r+1)^2}.
\label{eq:outcome_exact}
\end{equation}
In the limit of large $j$, this expression reduces to $R_\infty=\pi^2/3-3\simeq0.289868$.

It is instructive to compare this result with the mean probability $\langle Y\rangle=1/2$ that two independently chosen initial configurations reach the same attractor on a given realization of the map. Despite sharing their initial configuration, searches on independent maps are less likely to reach the same attractor in the limit of large $j$. This difference reflects the correlations between searches induced by a common realization of the map: once two trajectories on the same map encounter a common configuration, their subsequent evolution is identical.

\subsection{Predictability of evolutionary trajectories}
\label{sec:trajectory_predictability}

The reproducibility of evolutionary outcomes does not imply the reproducibility of the trajectories leading to those outcomes. The distinction between the predictability of individual trajectories and the probabilistic predictability of their eventual destinations has recently received renewed attention in the study of complex systems~\cite{lohmann2024}. Here, the loss of trajectory predictability originates from quenched disorder rather than chaotic dynamics. To quantify evolutionary predictability, we follow the approach used in studies of adaptive walks and imitative learning~\cite{roy2009,lobkovsky2012,campos2019}.

Let $\gamma=(j_0,j_1,\ldots,j_\ell)$ denote a trajectory starting from configuration $j_0=j$, with $j_0>j_1>\cdots>j_\ell$, where the terminal configuration $j_\ell$ is an attractor. The probability of observing this trajectory over independent realizations of the adaptive map is
\begin{equation}
\mathcal{O}(\gamma)=\prod_{m=0}^{\ell}\frac{1}{j_m},
\label{eq:path_probability}
\end{equation}
where the last factor accounts for the condition that $j_\ell$ is a fixed point.

We introduce the power sums of the trajectory probabilities,
\begin{equation}
P_q(j)=\sum_{\gamma}\mathcal{O}(\gamma)^q, \qquad q\geq0,
\label{eq:path_power_sums}
\end{equation}
where the sum extends over all possible trajectories starting from configuration $j$. For integer $q>1$, $P_q(j)$ is the probability that $q$ searches on independent realizations of the map follow exactly the same trajectory.

Conditioning on the first step of the trajectory, we obtain
\begin{equation}
P_q(j)=\frac{1}{j^q}\left[1+\sum_{k=1}^{j-1}P_q(k)\right],
\label{eq:path_predictability_recursion}
\end{equation}
with $P_q(1)=1$. The first term inside the brackets corresponds to the trajectory that terminates immediately at configuration $j$. It follows that $(j+1)^qP_q(j+1)=(j^q+1)P_q(j)$, which yields the exact expression
\begin{equation}
P_q(j)=\frac{1}{j^q}\prod_{k=1}^{j-1}\left(1+\frac{1}{k^q}\right).
\label{eq:path_predictability_exact}
\end{equation}

The asymptotic behavior of $P_q(j)$ depends qualitatively on whether $q$ is greater or smaller than unity. For $q>1$, the infinite product converges and we obtain
\begin{equation}
P_q(j)\sim C_q j^{-q}, \qquad C_q=\prod_{k=1}^{\infty}\left(1+\frac{1}{k^q}\right).
\label{eq:path_predictability_asymptotic}
\end{equation}
In contrast, for $0<q<1$, taking the logarithm of equation~(\ref{eq:path_predictability_exact}) and using $\ln(1+k^{-q})\sim k^{-q}$ for large $k$ yields
\begin{equation}
\ln P_q(j)\sim\frac{j^{1-q}}{1-q}.
\label{eq:path_predictability_low_q}
\end{equation}
The marginal case $q=1$ corresponds to the normalization of the trajectory probabilities, $P_1(j)=1$.

The power sums $P_q(j)$ determine the R\'enyi entropies of the trajectory probability distribution~\cite{renyi1961},
\begin{equation}
H_q(j)=\frac{1}{1-q}\ln P_q(j), \qquad q\geq0,\quad q\neq1.
\label{eq:trajectory_renyi_entropy}
\end{equation}
According to equation~(\ref{eq:path_predictability_asymptotic}), for fixed $q>1$ these entropies grow logarithmically with $j$,
\begin{equation}
H_q(j)=\frac{q}{q-1}\ln j-\frac{\ln C_q}{q-1}+o(1),
\label{eq:trajectory_renyi_asymptotic}
\end{equation}
whereas for fixed $0<q<1$ equation~(\ref{eq:path_predictability_low_q}) yields the algebraic growth
\begin{equation}
H_q(j)\sim\frac{j^{1-q}}{(1-q)^2}.
\label{eq:trajectory_renyi_low_q}
\end{equation}
The Shannon entropy is obtained by taking the limit $q\to1$ in equation~(\ref{eq:trajectory_renyi_entropy}). Using equation~(\ref{eq:path_predictability_exact}), we find
\begin{equation}
H_1(j)=-\left.\frac{\partial}{\partial q}\ln P_q(j)\right|_{q=1}=\ln j+\sum_{k=1}^{j-1}\frac{\ln k}{k+1}.
\label{eq:trajectory_shannon_entropy}
\end{equation}
For large $j$, we obtain
\begin{equation}
H_1(j)=\frac{1}{2}(\ln j)^2+\ln j+O(1).
\label{eq:trajectory_shannon_asymptotic}
\end{equation}
Hence, the Shannon entropy exhibits an intermediate asymptotic behavior between the algebraic growth of the R\'enyi entropies for $0<q<1$ and their logarithmic growth for $q>1$. Neither asymptotic expression is uniform as $q\to1$.

The origin of these qualitatively different regimes becomes apparent when we interpret $P_q(j)$ as a partition function in the space of evolutionary trajectories. Introducing the effective energy $E(\gamma)=-\ln\mathcal{O}(\gamma)$, we can write
\begin{equation}
P_q(j)=\sum_\gamma \exp[-qE(\gamma)],
\label{eq:trajectory_partition_function}
\end{equation}
where $q$ plays the role of an inverse temperature. The corresponding normalized trajectory measure is
\begin{equation}
\mu_q(\gamma)=\frac{\mathcal{O}(\gamma)^q}{P_q(j)}.
\label{eq:generalized_trajectory_measure}
\end{equation}
For $q=0$, all possible trajectories are equally probable, whereas for $q=1$ we recover the actual probability distribution of evolutionary trajectories. Increasing $q$ favors trajectories with larger probabilities.
For integer $q>1$, the measure $\mu_q(\gamma)$ has a natural replica interpretation: it is the probability distribution of the common trajectory of $q$ independent searches, conditional on all searches following exactly the same trajectory. Hence, $q$ plays the dual role of a replica number and an effective inverse temperature. This dual interpretation is reminiscent of partially annealed spin-glass models, in which the replica number is determined by the ratio of the temperatures associated with the fast and slow degrees of freedom~\cite{coolen1993,poderoso2007}.

Since every trajectory starting from configuration $j$ is uniquely specified by a subset of the configurations $\{1,\ldots,j-1\}$, the factorization in equation~(\ref{eq:path_predictability_exact}) implies that the events of including distinct configurations in a trajectory are statistically independent under the measure $\mu_q$. In particular, the probability that configuration $k<j$ belongs to a trajectory is
\begin{equation}
p_q(k)=\frac{k^{-q}}{1+k^{-q}}=\frac{1}{1+k^q}.
\label{eq:generalized_visiting_probability}
\end{equation}
Equivalently, the generalized trajectory ensemble can be viewed as a system of independent occupation variables with single-configuration energies $\ln k$.

Let $\langle L_j\rangle_q$ denote the mean number of strictly fitness-increasing steps in a trajectory under the measure $\mu_q$. Equation~(\ref{eq:generalized_visiting_probability}) yields
\begin{equation}
\langle L_j\rangle_q=\sum_{k=1}^{j-1}\frac{1}{1+k^q}.
\label{eq:generalized_walk_length}
\end{equation}
The asymptotic behavior of the mean trajectory length is then
\begin{equation}
\langle L_j\rangle_q\sim
\begin{cases}
j/2, & q=0,\\[3pt]
j^{1-q}/(1-q), & 0<q<1,\\[3pt]
\ln j, & q=1,\\[3pt]
\ell_q, & q>1,
\end{cases}
\label{eq:generalized_walk_length_asymptotic}
\end{equation}
where $\ell_q=\sum_{k=1}^{\infty}(1+k^q)^{-1}$ is finite for $q>1$.

Thus, the actual evolutionary dynamics, corresponding to $q=1$, lies precisely at the boundary between two qualitatively different regimes of the generalized trajectory ensemble: one in which the mean trajectory length diverges algebraically and another in which it remains finite. At this boundary, the mean trajectory length diverges only logarithmically, in agreement with the results of Section~\ref{sec:original}. In particular, although typical evolutionary trajectories become arbitrarily long as $j$ increases, the power sums $P_q(j)$ for $q>1$ are dominated by trajectories whose lengths remain finite. This transition in the generalized trajectory ensemble provides a statistical-mechanical interpretation of the distinct asymptotic behaviors of the R\'enyi and Shannon entropies.

Of particular interest is the probability $P_2(j)$ that two independent searches follow exactly the same trajectory. Using Euler's infinite-product representation of the hyperbolic sine~\cite{abramowitz1964}, we obtain
\begin{equation}
P_2(j)\sim\frac{\sinh\pi}{\pi j^2}.
\label{eq:path_predictability_q2}
\end{equation}

The R\'enyi entropies provide a natural definition of the effective number of evolutionary trajectories of order $q$,
\begin{equation}
\mathcal{N}_{\mathrm{eff}}^{(q)}(j)=\exp[H_q(j)]=[P_q(j)]^{1/(1-q)},
\label{eq:effective_number_definition}
\end{equation}
where the expression for $q=1$ is understood as the continuous limit, $\mathcal{N}_{\mathrm{eff}}^{(1)}(j)=\exp[H_1(j)]$. The effective number of trajectories usually considered in studies of evolutionary predictability~\cite{roy2009,campos2019} corresponds to $q=2$.

Since every subset of the $j-1$ configurations of higher fitness than the initial configuration $j$ defines a possible trajectory, the total number of possible trajectories is
\begin{equation}
\mathcal{N}(j)=\mathcal{N}_{\mathrm{eff}}^{(0)}(j)=2^{j-1},
\label{eq:number_paths}
\end{equation}
in agreement with equation~(\ref{eq:path_predictability_exact}) for $q=0$. The empty subset corresponds to immediate termination at configuration $j$. Note that equation~(\ref{eq:number_paths}) counts trajectories across realizations of the adaptive map, rather than selectively accessible trajectories on a given fitness landscape, as considered, for instance, in~\cite{schmiegelt2014}. For a given realization of the adaptive map, there is only one trajectory associated with each initial configuration.

On the other hand, equation~(\ref{eq:path_predictability_q2}) yields
\begin{equation}
\mathcal{N}_{\mathrm{eff}}^{(2)}(j)=\frac{1}{P_2(j)}\sim\frac{\pi}{\sinh\pi}j^2.
\label{eq:effective_number_paths}
\end{equation}
More generally, the effective number of trajectories grows exponentially for $q=0$, as a stretched exponential for $0<q<1$, and algebraically for $q>1$. The Shannon effective number grows faster than any power of $j$ but more slowly than any stretched exponential $\exp(cj^\delta)$ with $c,\delta>0$. These qualitatively different growth rates reflect the strong heterogeneity of the trajectory probabilities and illustrate analytically the distinction between the number of evolutionary pathways and evolutionary repeatability emphasized by Roy~\cite{roy2009}.

In studies of evolutionary predictability, it is often useful to compare trajectories that have both their initial and final configurations in common~\cite{roy2009,lobkovsky2011,campos2019}. Let $P_2(j\mid r)$ denote the probability that two searches on independent realizations of the map follow exactly the same trajectory, conditional on both searches starting from configuration $j$ and terminating at configuration $r$.

For $r<j$, summing the squared trajectory probabilities over all subsets of the intermediate configurations $\{r+1,\ldots,j-1\}$ and dividing by $Q_j(r)^2$ yields
\begin{equation}
P_2(j\mid r)=\frac{1}{j^2r^2Q_j(r)^2}\prod_{k=r+1}^{j-1}\left(1+\frac{1}{k^2}\right)=\frac{(r+1)^2}{j^2}\prod_{k=r+1}^{j-1}\left(1+\frac{1}{k^2}\right).
\label{eq:conditional_path_predictability}
\end{equation}
In particular, for searches that reach the global fitness maximum, comparison with equation~(\ref{eq:path_predictability_exact}) yields the exact relation
\begin{equation}
P_2(j\mid1)=2P_2(j), \qquad j>1.
\label{eq:optimal_path_predictability}
\end{equation}
Thus, conditioning the searches on reaching the global fitness maximum doubles their trajectory predictability without changing its algebraic decay.

\begin{figure}[t]
\centering
\includegraphics[width=\textwidth]{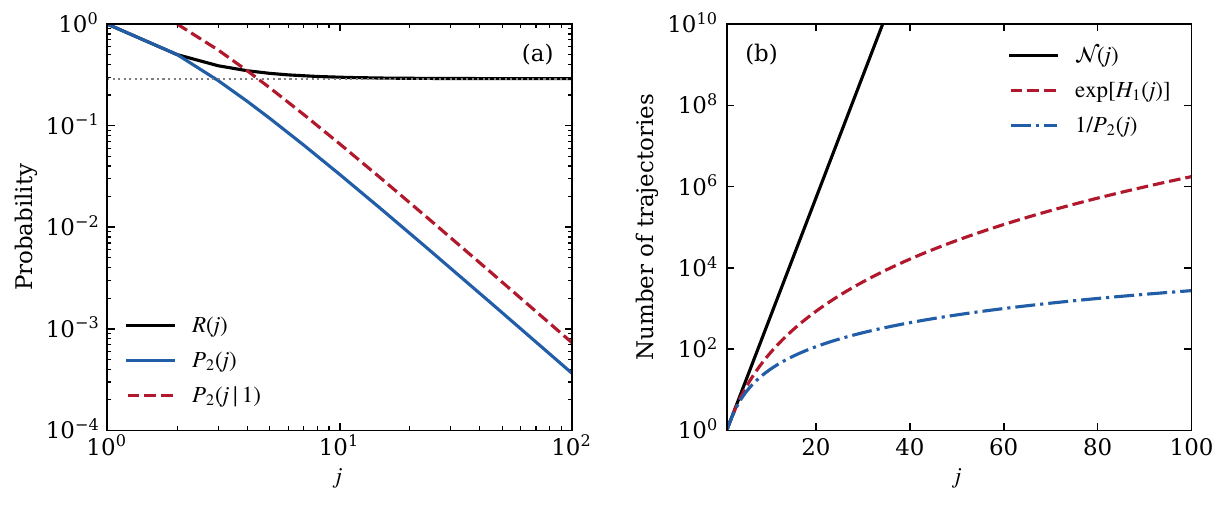}
\caption{Evolutionary predictability on independent realizations of the adaptive map. (a) Probability $R(j)$ that two searches starting from configuration $j$ reach the same attractor, probability $P_2(j)$ that they follow exactly the same trajectory, and conditional probability $P_2(j\mid1)$ that they follow exactly the same trajectory given that both reach the global fitness maximum. The horizontal dotted line indicates the limiting value $R_\infty=\pi^2/3-3$. (b) Total number $\mathcal{N}(j)$ of possible trajectories, Shannon effective number $\exp[H_1(j)]$, and effective number of order two $1/P_2(j)$. These quantities correspond to the effective numbers of trajectories of orders $q=0$, $1$ and $2$, respectively. All curves are obtained from the exact analytical expressions. Note the logarithmic scales on both axes in panel (a) and on the vertical axis in panel (b).}
\label{fig:trajectory_predictability}
\end{figure}

Figure~\ref{fig:trajectory_predictability}(a) illustrates the contrasting behaviors of outcome reproducibility and trajectory predictability: the former approaches a nonzero constant, whereas the latter vanishes algebraically, even when both searches reach the global fitness maximum. Figure~\ref{fig:trajectory_predictability}(b) illustrates the markedly different growth rates of the effective numbers of trajectories of orders $q=0$, $1$ and $2$. Taken together, these results show that neither the reproducibility of evolutionary outcomes nor the number of possible evolutionary pathways alone provides an adequate characterization of trajectory predictability.

\subsection{Overlap between evolutionary trajectories}
\label{sec:trajectory_overlap}

The probability of observing two identical trajectories does not provide information about the similarity between distinct trajectories. In studies of adaptive walks on fitness landscapes, this similarity is usually quantified by measures of path divergence that rely on a distance between configurations~\cite{lobkovsky2011,campos2019}. Since the adaptive map does not possess an underlying metric structure, we consider instead the number of configurations shared by two trajectories, which provides a measure of their overlap without requiring additional geometric assumptions.

According to equation~(\ref{eq:generalized_visiting_probability}) with $q=1$, the probability that a trajectory starting from configuration $j$ visits configuration $k<j$ is $1/(k+1)$, and the events of visiting distinct configurations are statistically independent.

Consider two trajectories starting from configuration $j$ on independent realizations of the adaptive map. Let $I_j$ denote the number of configurations shared by the two trajectories, including their common initial configuration. The independence of the visiting events implies that
\begin{equation}
I_j=1+\sum_{k=1}^{j-1}Z_k,
\label{eq:overlap_bernoulli}
\end{equation}
where the $Z_k$ are independent Bernoulli random variables with $\Pr(Z_k=1)=1/(k+1)^2$. Consequently, the probability-generating function of $I_j$ is
\begin{equation}
\langle z^{I_j}\rangle=z\prod_{k=2}^{j}\left(1+\frac{z-1}{k^2}\right).
\label{eq:overlap_generating}
\end{equation}
In particular, the mean and variance of $I_j$ are
\begin{equation}
\langle I_j\rangle=\sum_{k=1}^{j}\frac{1}{k^2}, \qquad \operatorname{Var}(I_j)=\sum_{k=1}^{j}\left(\frac{1}{k^2}-\frac{1}{k^4}\right).
\label{eq:mean_overlap}
\end{equation}
Both quantities remain finite in the limit of large $j$, with
\begin{equation}
\langle I_\infty\rangle=\frac{\pi^2}{6}, \qquad \operatorname{Var}(I_\infty)=\frac{\pi^2}{6}-\frac{\pi^4}{90}.
\label{eq:overlap_moments}
\end{equation}

A particularly simple result concerns the probability that the trajectories have no configuration in common other than their initial configuration:
\begin{equation}
\Pr(I_j=1)=\prod_{k=2}^{j}\left(1-\frac{1}{k^2}\right)=\frac{j+1}{2j}\longrightarrow\frac{1}{2}.
\label{eq:no_overlap}
\end{equation}

These results reveal a strong contrast between the lengths of the trajectories and the number of configurations they share. Whereas the mean number of configurations visited by a trajectory grows logarithmically with $j$ and its relative fluctuations vanish, the mean number of shared configurations remains finite. Consequently, the normalized trajectory overlap, defined as the fraction of configurations visited by one trajectory that are also visited by the other, vanishes in probability in the limit of large $j$. The lack of trajectory predictability is therefore not merely a consequence of the existence of many slightly different paths. Rather, trajectories on independent maps are nearly disjoint, with half of the pairs sharing no configuration other than their common initial configuration in the limit of large $j$.

\section{Discussion}
\label{sec:discussion}

The adaptive map was originally introduced~\cite{fontanari1991} to investigate whether the multivalley structure observed in random dynamical systems survives the constraints imposed by evolutionary adaptation. The present analysis establishes that this structure is remarkably robust. Despite the elimination of periodic attractors other than fixed points, the adaptive map retains the essential statistical properties of the classical random map~\cite{derrida1986multivalley}, namely, the existence of macroscopic basins of attraction and the lack of self-averaging of their weights. The identification of the basin partition with the cycles of a uniformly random permutation provides a simple probabilistic explanation for the emergence of these properties. In particular, the coalescence of evolutionary trajectories generates correlations that persist in the thermodynamic limit, despite the statistical independence of the entries of the adaptive map.

Since the adaptive map dispenses with the geometry of the configuration space, conventional measures of fitness landscape ruggedness cannot be defined intrinsically. Nevertheless, the multiplicity of attractors and the statistical properties of their basins provide a dynamical characterization of the complexity of evolutionary searches. Interestingly, although the number of attractors diverges logarithmically with the size of the configuration space, their density vanishes in the thermodynamic limit, while the basin weights exhibit macroscopic sample-to-sample fluctuations. Hence, a vanishing density of evolutionary traps does not preclude a nontrivial multivalley structure. Moreover, the uniform distribution of the basin weight of the global fitness maximum shows that even the evolutionary accessibility of the optimal configuration, as measured by the fraction of initial configurations that evolve toward it, is not a self-averaging property.

The connection with Poisson--Dirichlet distributions clarifies the nature of the analogy between the multivalley structure of random dynamical systems and that of mean-field spin glasses originally proposed by Derrida and Flyvbjerg~\cite{derrida1986multivalley}. Although the basin weights of the classical and adaptive maps and the pure-state weights of spin glasses with one-step replica symmetry breaking belong to the same broad family of random partitions, they occupy distinct regions of its parameter space. The differences manifest themselves not only in the relations between the moments of the weight distributions but also in the singularities of the probability density of their second-order power sum. Thus, the existence of macroscopic weights and the lack of self-averaging, although characteristic features of these disordered systems, do not imply statistical equivalence of their multivalley structures.

From an evolutionary perspective, perhaps the most important result of our analysis is the distinction between the reproducibility of evolutionary outcomes and the predictability of evolutionary histories. Searches starting from the same configuration on independent realizations of the adaptive map retain a substantial probability of reaching the same attractor, even when the probability of following exactly the same trajectory becomes arbitrarily small. Furthermore, the vanishing normalized overlap between trajectories shows that this loss of predictability is not simply due to minor variations in otherwise similar evolutionary histories. Even conditioning the searches on reaching the global fitness maximum does not restore trajectory predictability. These results provide an analytically tractable illustration of how the eventual destinations of a complex dynamical system can remain probabilistically predictable despite the unpredictability of the individual trajectories~\cite{lohmann2024}.

The statistical-mechanical interpretation of the trajectory probability distribution provides further insight into the origin of this phenomenon. The order $q$ of the power sums of the trajectory probabilities plays the dual role of a replica number and an effective inverse temperature, reminiscent of the physical interpretation of replicas in partially annealed disordered systems~\cite{coolen1993,poderoso2007}. Remarkably, the actual evolutionary process corresponds to the marginal case $q=1$, separating a regime in which the mean trajectory length remains finite from one in which it diverges algebraically with the initial fitness rank. Hence, the higher-order power sums probe a qualitatively different ensemble of trajectories from that sampled by the actual evolutionary dynamics. In particular, the trajectories that contribute most significantly to evolutionary repeatability are atypically short. This observation explains why the effective number of trajectories inferred from the probability of reproducing an entire trajectory is so much smaller than that inferred from the Shannon entropy. More generally, the qualitatively different asymptotic behaviors of the effective numbers of different orders show that trajectory diversity cannot be adequately characterized by a single measure.

An important qualification concerns the nature of the variability considered here. In most studies of evolutionary predictability, different stochastic searches are performed on the same fitness landscape~\cite{roy2009,lobkovsky2011,lobkovsky2012,devisser2014}. In contrast, the dynamics of the adaptive map is deterministic, and the variability of trajectories starting from the same configuration originates entirely from differences between realizations of the map. Thus, our analysis isolates the contribution of quenched disorder to evolutionary unpredictability. The coexistence of reproducible outcomes and unpredictable histories does not require stochastic dynamics, chaotic trajectories, or changes in the fitness ordering of the configurations.

A natural extension of the present work is to investigate how these results are modified when restrictions are imposed on the number of configurations that can be reached directly from a given configuration. Such restrictions would allow us to examine the role of mutational connectivity in the emergence of macroscopic basins and in the statistical properties of evolutionary trajectories. Another question concerns the sensitivity of evolutionary outcomes and trajectories to small changes in the map, rather than to the complete renewal of the disorder considered here. The exact results obtained in the present work provide a reference against which the effects of these additional sources of complexity can be assessed.

The adaptive map illustrates how a nontrivial statistical organization of evolutionary searches can emerge from a remarkably simple deterministic dynamics. Its most distinctive feature is the coexistence of macroscopic concentration of basin weights with the absence of concentration on individual evolutionary trajectories across realizations of the disorder. In this sense, the model provides an exact example of a system in which the predictability of the destination survives the loss of predictability of the journey.


\section*{Acknowledgments}

JFF is partially supported by  Conselho Nacional de Desenvolvimento Cient\'{\i}fico e Tecnol\'ogico  grant number 300200/2026-9.

\bigskip

\appendix

\section{Statistics of the number of attractors and adaptive-walk lengths}
\label{app:attractors_walks}
\renewcommand{\theequation}{A.\arabic{equation}}
\setcounter{equation}{0}
\renewcommand{\thefigure}{A\arabic{figure}}
\setcounter{figure}{0}

Since the indicator variables $X_j$ defined in Section~\ref{sec:original} are independent, equation~(\ref{eq:root_probability}) yields the probability-generating function of the total number of attractors $A_M=\sum_{j=1}^M X_j$,
\begin{equation}
\left\langle z^{A_M}\right\rangle=\prod_{j=1}^M\left(1+\frac{z-1}{j}\right)=\frac{\Gamma(M+z)}{\Gamma(z)\Gamma(M+1)}.
\label{eq:attractor_generating}
\end{equation}
Expanding this expression in powers of $z$, we obtain the exact distribution
\begin{equation}
\Pr(A_M=a)=\frac{1}{M!}\left[{M\atop a}\right], \qquad a=1,\ldots,M,
\label{eq:attractor_distribution}
\end{equation}
where $\left[{M\atop a}\right]$ denotes an unsigned Stirling number of the first kind~\cite{abramowitz1964}. The mean and variance follow directly from the independence of the $X_j$,
\begin{equation}
\langle A_M\rangle=H_M, \qquad \operatorname{Var}(A_M)=H_M-H_M^{(2)},
\label{eq:attractor_moments}
\end{equation}
where
\begin{equation}
H_M^{(q)}=\sum_{k=1}^M\frac{1}{k^q}, \qquad H_M=H_M^{(1)}
\end{equation}
are the generalized and ordinary harmonic numbers~\cite{abramowitz1964}, respectively.

To determine the distribution of the length $L_j$ of an adaptive walk starting from configuration $j$, we introduce the probability-generating function $G_j(z)=\langle z^{L_j}\rangle$. Conditioning on the first step of the walk yields
\begin{equation}
G_j(z)=\frac{1}{j}+\frac{z}{j}\sum_{k=1}^{j-1}G_k(z),
\label{eq:walk_recursion}
\end{equation}
with $G_1(z)=1$. The first term accounts for the possibility that configuration $j$ is itself an attractor. Comparing the recursion relations for $G_j(z)$ and $G_{j-1}(z)$, we obtain $jG_j(z)=(j-1+z)G_{j-1}(z)$, and hence
\begin{equation}
G_j(z)=\frac{\Gamma(j+z)}{\Gamma(1+z)\Gamma(j+1)}.
\label{eq:walk_generating}
\end{equation}
Comparison with equation~(\ref{eq:attractor_generating}) shows that $G_j(z)=z^{-1}\langle z^{A_j}\rangle$, so that $L_j$ and $A_j-1$ have the same distribution. In particular,
\begin{equation}
\Pr(L_j=\ell)=\frac{1}{j!}\left[{j\atop \ell+1}\right], \qquad \ell=0,\ldots,j-1.
\end{equation}
The corresponding mean and variance are
\begin{equation}
\langle L_j\rangle=H_j-1, \qquad \operatorname{Var}(L_j)=H_j-H_j^{(2)}.
\label{eq:walk_moments}
\end{equation}

Using the asymptotic expressions $H_j=\ln j+\gamma_{\mathrm{E}}+O(j^{-1})$ and $H_j^{(2)}=\pi^2/6+O(j^{-1})$, where $\gamma_{\mathrm{E}}$ is the Euler--Mascheroni constant~\cite{abramowitz1964}, we find
\begin{equation}
\begin{aligned}
\langle A_M\rangle&=\ln M+\gamma_{\mathrm{E}}+O(M^{-1}),\\
\operatorname{Var}(A_M)&=\ln M+\gamma_{\mathrm{E}}-\frac{\pi^2}{6}+O(M^{-1}),\\
\langle L_j\rangle&=\ln j+\gamma_{\mathrm{E}}-1+O(j^{-1}),\\
\operatorname{Var}(L_j)&=\ln j+\gamma_{\mathrm{E}}-\frac{\pi^2}{6}+O(j^{-1}).
\end{aligned}
\end{equation}
Thus, the relative standard deviations of $A_M$ and $L_j$ vanish as $(\ln M)^{-1/2}$ and $(\ln j)^{-1/2}$, respectively.

\section{Singularities of the probability density of the basin-weight power sum}
\label{app:singularities}
\renewcommand{\theequation}{B.\arabic{equation}}
\setcounter{equation}{0}
\renewcommand{\thefigure}{B\arabic{figure}}
\setcounter{figure}{0}

We analyze the singularities of the probability density $\Pi(Y)$ using the integral representation (\ref{eq:pi_integral}). We first examine the behavior of the density near the upper boundary of its support and then determine how the square-root kernel generates a hierarchy of singularities at $Y=1/n$.

\subsection{Behavior near the upper boundary}

For $Y>1/2$, the upper integration limit in equation~(\ref{eq:pi_integral}) is $b(Y)=1$. Hence, setting $Y=1-\epsilon$, we can rewrite that equation as
\begin{equation}
\Pi(1-\epsilon)=\frac{1}{2}\int_0^1\frac{\Pi(t)\,\mathrm{d}t}{\sqrt{1-\epsilon(1+t)}}+\frac{1}{2}\int_{1-\epsilon}^1\frac{\Pi(t)\,\mathrm{d}t}{\sqrt{1-\epsilon(1+t)}}.
\end{equation}
Taking the limit $\epsilon\to0^+$ and using the normalization of the probability density, we obtain
\begin{equation}
\Pi(1^-)=\frac{1}{2}.
\label{eq:pi_endpoint}
\end{equation}
Expanding the kernel of the first integral in powers of $\epsilon$ gives
\begin{equation}
\frac{1}{2}\int_0^1\frac{\Pi(t)\,\mathrm{d}t}{\sqrt{1-\epsilon(1+t)}}=\frac{1}{2}+\frac{\epsilon}{4}(1+\langle Y\rangle)+O(\epsilon^2).
\end{equation}
Since $\langle Y\rangle=1/2$, the coefficient of $\epsilon$ is $3/8$. The second integral contributes $\epsilon\Pi(1^-)/2+O(\epsilon^2)=\epsilon/4+O(\epsilon^2)$. Combining these contributions yields the endpoint expansion (\ref{eq:endpoint_expansion}).

\subsection{The singularity at $Y=1/2$}

The singularity at $Y=1/2$ arises from the change in the upper integration limit $b(Y)$ in equation~(\ref{eq:pi_integral}). For $Y<1/2$, the second integral in that equation has the form
\begin{equation}
\frac{1}{\sqrt{1-Y}}\int_Y^{Y/(1-Y)}\frac{\Pi(t)}{\sqrt{Y/(1-Y)-t}}\,\mathrm{d}t,
\end{equation}
whereas for $Y>1/2$ the upper integration limit is fixed at $t=1$.

To isolate the leading singular contribution, we replace $\Pi(t)$ near the upper boundary by its limiting value $\Pi(1^-)=1/2$. The resulting integral is
\begin{equation}
\frac{1}{2}\int_Y^{b(Y)}\frac{\mathrm{d}t}{\sqrt{Y-(1-Y)t}}=\frac{Y-\sqrt{(2Y-1)_+}}{1-Y}.
\end{equation}
The term $Y/(1-Y)$ is regular at $Y=1/2$, whereas the second term generates a one-sided square-root singularity. Setting $Y=1/2+\epsilon$ with $\epsilon>0$, we obtain
\begin{equation}
-\frac{\sqrt{2Y-1}}{1-Y}=-2\sqrt{2\epsilon}+O(\epsilon^{3/2}).
\end{equation}
The remaining contributions to the integral equation do not affect this leading square-root term. Hence, we recover equation~(\ref{eq:first_singularity}), with a divergent right derivative and a finite left derivative at $Y=1/2$.

\subsection{Propagation of the singularities}

The remaining singularities arise from the propagation of the square-root singularity at $Y=1/2$ by the integral operator. Specifically, write the leading nonanalytic contribution near $y_n=1/n$ in the form
\begin{equation}
\Pi_{\mathrm{sing}}(Y)=A_n(Y-y_n)_+^{\alpha_n},
\label{eq:singular_ansatz}
\end{equation}
where $n\geq2$. Equation~(\ref{eq:first_singularity}) gives $\alpha_2=1/2$ and $A_2=-2\sqrt{2}$.

Consider now $Y$ in the neighborhood of $y_{n+1}=1/(n+1)$. The upper integration limit can be written as
\begin{equation}
b\left(\frac{1}{n+1}+\epsilon\right)=\frac{1}{n}+\frac{(n+1)^2}{n^2}\epsilon+O(\epsilon^2).
\label{eq:upper_expansion}
\end{equation}
Thus, as $Y$ increases through $y_{n+1}$, the upper integration limit crosses the singularity at $t=y_n$. Substituting equation~(\ref{eq:singular_ansatz}) into the second integral in equation~(\ref{eq:pi_integral}), we find that the singular contribution inherited from $y_n$ is
\begin{equation}
\frac{A_n}{\sqrt{1-Y}}\int_{1/n}^{b(Y)}\frac{(t-1/n)^{\alpha_n}}{\sqrt{b(Y)-t}}\,\mathrm{d}t
\end{equation}
for $b(Y)>1/n$, and zero otherwise.

Using the identity
\begin{equation}
\int_0^\Delta\frac{x^\alpha}{\sqrt{\Delta-x}}\,\mathrm{d}x=\Delta^{\alpha+1/2}\mathrm{B}(\alpha+1,1/2),
\end{equation}
we obtain
\begin{equation}
\frac{A_n}{\sqrt{1-Y}}\mathrm{B}(\alpha_n+1,1/2)\left[b(Y)-\frac{1}{n}\right]_+^{\alpha_n+1/2}.
\end{equation}
Since $1-Y=n/(n+1)+O(\epsilon)$, comparison with equation~(\ref{eq:singular_ansatz}) yields $\alpha_{n+1}=\alpha_n+1/2$, and hence $\alpha_n=(n-1)/2$. The corresponding amplitudes satisfy the recursion
\begin{equation}
A_{n+1}=A_n\left(\frac{n+1}{n}\right)^{n+1/2}\mathrm{B}\left(\frac{n+1}{2},\frac{1}{2}\right).
\label{eq:amplitude_recursion}
\end{equation}

To obtain an explicit expression for $A_n$, we use the relation between the beta and gamma functions to rewrite equation~(\ref{eq:amplitude_recursion}) as
\begin{equation}
A_{n+1}=A_n\left(\frac{n+1}{n}\right)^{n+1/2}\frac{\sqrt{\pi}\,\Gamma((n+1)/2)}{\Gamma((n+2)/2)}.
\end{equation}
Iterating this recursion from $A_2=-2\sqrt{2}$ and using
\begin{equation}
\prod_{k=2}^{n-1}\left(\frac{k+1}{k}\right)^{k+1/2}=\frac{n^{n-1/2}}{2^{3/2}(n-1)!}
\end{equation}
yields
\begin{equation}
A_n=-\frac{\pi^{(n-1)/2}n^{n-1/2}}{2(n-1)!\,\Gamma((n+1)/2)},
\end{equation}
which is equation~(\ref{eq:singular_amplitudes}) of the main text.

\end{document}